\documentclass[twocolumn]{aastex701}

\usepackage{amssymb}
\usepackage{graphicx}
\usepackage{xspace}

\DeclareRobustCommand{\Hi}{H\,\textsc{i}\xspace}

\makeatletter
\AtBeginDocument{%
  \@ifundefined{NAT@nmfmt}{}{%
    \renewcommand{\NAT@nmfmt}[1]{\textcolor{black}{#1}}%
  }%
}
\makeatother

\begin{document}

\title{Sub-parsec opposite line-of-sight magnetic fields in starless cloud B227}

\author[orcid=0009-0006-7773-3845]{Chenrui Li}
\affiliation{National Astronomical Observatories, Chinese Academy of Sciences, Beijing 100101, China}
\affiliation{University of Chinese Academy of Sciences, Beijing 100049, China}
\email{licr@bao.ac.cn}

\author[orcid=0000-0003-3010-7661]{Di Li}
\affiliation{New Cornerstone Science Laboratory, Department of Astronomy, Tsinghua University, Beijing 100084, China}
\affiliation{State Key Laboratory of Radio Astronomy and Technology, National Astronomical Observatories, Chinese Academy of Sciences, Beijing 100101, China}
\email[show]{dili@tsinghua.edu.cn}
\correspondingauthor{Di Li}

\author[orcid=0000-0001-8516-2532]{Tao-Chung Ching}
\affiliation{National Astronomical Observatories, Chinese Academy of Sciences, Beijing 100101, China}
\affiliation{Academia Sinica Institute of Astronomy and Astrophysics, 11F of Astronomy-Mathematics Building, AS/NTU, No. 1, Sec. 4, Roosevelt Road, Taipei 10617, Taiwan, ROC}
\email[show]{chingtaochung@gmail.com}
\correspondingauthor{Tao-Chung Ching}

\author[orcid=0000-0002-7456-8067]{Carl Heiles}
\affiliation{University of California, Berkeley, CA 94720, USA}
\email{heiles@astro.berkeley.edu}

\author[orcid=0000-0002-4217-5138]{Timothy Robishaw}
\affiliation{Dominion Radio Astrophysical Observatory, Herzberg Astronomy and Astrophysics Research Centre, National Research Council Canada, 717 White Lake Road, Kaleden, BC V0H 1K0, Canada}
\affiliation{Department of Mathematics, Physics and Statistics, University of British Columbia, Okanagan Campus, Kelowna, BC V1V 1V7, Canada}
\email{tim.robishaw+drao@gmail.com}

\author[orcid=0000-0002-9151-1388]{Sihan Jiao}
\affiliation{National Astronomical Observatories, Chinese Academy of Sciences, Beijing 100101, China}
\email{sihanjiao@nao.cas.cn}

\author[orcid=0000-0003-3957-9067]{Xunzhou Chen}
\affiliation{School of Physics, Hangzhou Dianzi University, Hangzhou, China}
\affiliation{National Astronomical Data Center Zhijiang Branch, Hangzhou, China}
\email{cxz@hdu.edu.cn}

\author[orcid=0000-0002-4541-0607]{Ekta Sharma}
\affiliation{Kavli Institute for Astronomy and Astrophysics, Peking University, Beijing 100871, China}
\email{ektasharma.astro@gmail.com}

\author[orcid=0009-0007-4451-4942]{Yuchen Nie}
\affiliation{New Cornerstone Science Laboratory, Department of Astronomy, Tsinghua University, Beijing 100084, China}
\email{nieyuchen19@mails.ucas.ac.cn}

\begin{abstract}
Dense molecular clouds have to overcome magnetic support to form stars. Direct measurements of field strength remain rare.
Using the \Hi narrow self-absorption (HINSA) technique calibrated for the Five-hundred-meter Aperture Spherical radio Telescope (FAST), we report two robust Zeeman detections with opposite signs in the starless cloud B227, separated by 0.7 parsecs.
The spatial correspondence between the magnetic field sign reversal and the gas velocity structure suggests that internal gas motions may be associated with distortions of the magnetic field.
Under the adopted statistical estimate $B_{\rm tot}=2|B_{\rm los}|$, both the core and envelope are inferred to be magnetically supercritical, suggesting that magnetic support alone may be insufficient to balance gravity.
In regions where opposite fields are unresolved within a beam and overlap in velocity, Zeeman signals can partially cancel, biasing mass-to-flux ratio estimates.
Such cancellation affects the inferred magnetic criticality and helps explain discrepancies between Zeeman measurements and the Davis–Chandrasekhar–Fermi (DCF) estimates.
Magnetic field geometry is therefore a critical observable in the cloud-to-core transition.
\end{abstract}

\section{Introduction}
Molecular clouds that form stars are strongly magnetized, whereas the stars that emerge from them are only weakly magnetized \citep{1956Mestel,2007McKeeOstriker}. 
This contrast implies that magnetic flux must be substantially reduced during gravitational collapse. 
How magnetic fields regulate the formation and evolution of molecular clouds and how they gradually lose their ability to support them against gravitational collapse remain poorly understood.
In classical magnetically regulated models, strong and ordered magnetic fields support clouds against gravity, and collapse proceeds only after ambipolar diffusion gradually produces magnetically supercritical cores \citep{1976Mouschovias,1987Shu, 2007McKeeOstriker}.
By contrast, turbulence-regulated models and simulations argue that supersonic turbulent flows can rapidly assemble gravitationally unstable structures while dynamically reshaping the field \citep{1999PadoanNordlund,2004MacLowKlessen,2012FederrathKlessen}.

Zeeman splitting offers the most direct measurement of the magnetic field strength in the interstellar medium and also distinguishes between fields directed toward and away from the observer. 
Previous Zeeman observations probed consistent line-of-sight magnetic field directions at sub-pc scales within individual clouds (e.g., Barnard 1: \citeauthor{1989Goodman} \citeyear{1989Goodman}; \citeauthor{1993Heiles} \citeyear{1993Heiles}; DR21OH: \citeauthor{1999CrutcherTroland} \citeyear{1999CrutcherTroland}; L1544: \citeauthor{2000Crutcher} \citeyear{2000Crutcher}; \citeauthor{2022Ching} \citeyear{2022Ching}; L1448-CO: \citeauthor{2008Troland} \citeyear{2008Troland}; TMC1: \citeauthor{2008Troland} \citeyear{2008Troland}; \citeauthor{2019Nakamura} \citeyear{2019Nakamura}; \citeauthor{2021Koley} \citeyear{2021Koley};\citeauthor{2022Koley} \citeyear{2022Koley}). 
It is commonly assumed that magnetic field lines are straight and parallel in molecular clouds, i.e., that a uniform large-scale mean field dominates over turbulent perturbations.
This assumption is well motivated by ambipolar diffusion theory \citep{1999Mouschovias} and magnetohydrodynamic (MHD) simulations \citep{2001Ostriker,2008Nakamura}, but it breaks down at sub-cloud scales in the presence of supersonic turbulence \citep{2002Padoan}.
In turbulent media, lines of sight traversing multiple velocity or density structures can produce apparent $B_{\rm los}$ reversals without a true large-scale field reversal \citep{2012Lazarian,2012Bertram}.
A small number of observations have reported possible $B_{\rm los}$ sign reversals, although these cases were affected by limited sensitivity \citep{2009CrutcherHakobianTroland}.
Sensitive, spatially resolved Zeeman measurements across individual clouds therefore remain a crucial missing piece.

A promising probe of Zeeman splitting is HINSA.
Most previous Zeeman measurements in molecular clouds rely on OH and CN, because only a small number of abundant paramagnetic species have spectral lines with sufficiently large Zeeman splitting coefficients for detection \citep{2019Crutcher}.
OH Zeeman surveys primarily probe low- to intermediate-density molecular gas, with the sample of \citet{2008Troland} spanning $n({\rm H_2}) \simeq 200$--$6600~{\rm cm^{-3}}$ and having a median density of $1800~{\rm cm^{-3}}$.
OH Zeeman observations can also extend to higher-density environments ($n({\rm H_2}) \simeq10^6$--$10^7~{\rm cm^{-3}}$) through absorption toward dense photodissociation regions (PDRs) associated with H\,II regions and through maser emission from compact, dense gas \citep{2021Koley}.
CN Zeeman observations provide another probe of dense gas, sampling $n({\rm H_2}) \simeq 1.5\times10^5$--$10^6~{\rm cm^{-3}}$, although measurements remain limited to a small number of dense cores \citep{2008Falgarone}.
HINSA arises from cold atomic hydrogen well mixed with molecular gas in dark clouds \citep{2003LiGoldsmith} and therefore traces the transition from diffuse envelopes to denser molecular regions \citep{2016Xu}.
Because it is less affected by depletion and complex chemistry than many molecular tracers, it can trace gas across a broad range of physical conditions from atomic to molecular phases \citep{2003LiGoldsmith,2005GoldsmithLi}. 
Its narrow linewidth and strong absorption further make it particularly suitable for Zeeman measurements \citep{2022Ching}.
Combined with the high sensitivity of FAST \citep{2011Nan,2018Li}, HINSA makes it possible to probe spatial variations of the line-of-sight magnetic field within individual molecular clouds using a single tracer.

B227 (also known as L1570 or CB44) is an isolated starless molecular cloud at an early evolutionary stage, located at a distance of approximately 400~pc \citep{1974Bok,2013Eswaraiah}.
Its dynamical state remains uncertain.
The Davis--Chandrasekhar--Fermi (DCF) method \citep{1951Davis,1953Chandrasekhar} estimates the plane-of-sky magnetic field strength from the dispersion of polarization position angles, together with the gas density and nonthermal velocity dispersion.
It assumes small Alfvénic perturbations about an ordered magnetic field and isotropic turbulent motions \citep{2022Chen}.
Optical polarization analyses using DCF methods yield $B_{\rm pos}\simeq80$--$90~\mu{\rm G}$; combined with the measured extinction of B227 (Eq.~(7) in \citet{2011Chapman}), these estimates imply a magnetically subcritical state, suggesting magnetic support against gravity \citep{2013Eswaraiah}.
This inference contrasts with reported evidence for gravitational collapse \citep{2009Stutz}.
These conflicting assessments, together with the dependence of DCF estimates on assumed turbulence properties and geometry, motivate a direct Zeeman measurement of the line-of-sight magnetic field strength \citep{Skalidis2021, Guerra2023}. 
In addition, a ring-like enhancement of \Hi abundance has been identified in B227, suggesting an inside-out atomic-to-molecular transition \citep{Zuo2018}, making B227 an ideal target for HINSA Zeeman observations.

\section{Observations and Data Reduction} \label{sec:obs}

\subsection{FAST \Hi Zeeman Observations}
Zeeman observations toward B227 were carried out at 1420~MHz using the central beam of the L-band 19-beam receiver on FAST.
We separately observed two pointing positions, one toward the cloud's column density peak and the other in its northwestern envelope, hereafter referred to as the core and envelope positions, respectively.
The two positions are separated by $5.8'$.
The FAST beam has a full width at half maximum (FWHM) of $2.9'$, and the telescope pointing accuracy is $7.9''$.

The observations of B227 were conducted in the Tracking mode as part of FAST programs 2019a021S, PT2020\_0064, and PT2023\_0016 (PI: Tao-Chung Ching). 
The programs 2019a021S and PT2020\_0064 carried out observations toward the center of B227 (RA, Dec = 06:07:28.4, +19:28:04) on 2019 September 22, 2020 September 11, and 2021 February 22 with a total integration time of 3.8~hr. 
The observations of PT2023\_0016 were carried out toward an envelope position of B227 (RA, Dec = 06:07:16.09, +19:33:05.4) on 2024 May 07 and 2024 May 13 with a total integration time of 3.3~hr.

The receiver provides orthogonal linear polarizations followed by a temperature-stabilized noise injection system and low-noise amplifiers, producing X and Y polarization signals. 
The four correlations (XX, YY, XY, and YX) were recorded simultaneously using the ROACH backend. 
Observations were performed in the 31.25~MHz narrowband spectral-line mode with 65,536 channels, corresponding to a frequency resolution of 477~Hz, or a velocity resolution of $\sim0.10\ \mathrm{km\ s^{-1}}$ at the \Hi 21~cm line.

Observational setups and calibration procedures followed those described by \citet{2025Ching}.
Data reduction was performed using the RHSTK package developed by C.~Heiles and T.~Robishaw \citep{Heiles2022RHSTK}, 
including polarization calibration, bandpass correction, and construction of the Stokes $I$ and $V$ spectra.

\subsection{GALFA \Hi Data}
We use the Galactic Arecibo L-band Feed Array \Hi (GALFA-\Hi) survey data \citep{2018Peek} to probe the large-scale atomic gas surrounding B227. 
The GALFA-\Hi data provide a spectral-line cube with an angular resolution of $4'$ and a velocity resolution of $0.18\,\mathrm{km\,s^{-1}}$.
Unlike the FAST Zeeman observations, which sample discrete positions with high sensitivity, the GALFA-\Hi cube offers continuous spatial coverage of the \Hi emission. 
These data are used to examine the gas distribution and velocity structure, providing the environmental context for the Zeeman measurements.

\subsection{FCRAO CO Data}
The molecular gas associated with B227 is traced using archival $^{13}$CO($1-0$) and C$^{18}$O($1-0$) data obtained with the Five College Radio Astronomy Observatory (FCRAO; \citealp{2020Xu}). 
The data cubes have angular resolutions of $50.5''$ for $^{13}$CO and $50.7''$ for C$^{18}$O, with a spatial sampling of $\sim20''$ per pixel. 
The velocity resolution is $\sim0.066$~km~s$^{-1}$.
These data are used to characterize the kinematic structure of the molecular gas and to compare with the atomic gas traced by \Hi.

\subsection{\textit{Herschel} Dust Emission}

We use fully processed Level 3 \textit{Herschel} SPIRE \citep{Griffin2010A&A...518L...3G} 250/350/500~$\mu$m observations of B227 (ObsID: 1342228345), obtained in SpirePhotoLargeScan mode, to derive the gas column density. For detailed calculations, see Appendix \ref{appendix:sed}.

\begin{figure}
\centering
\includegraphics[width=\linewidth]{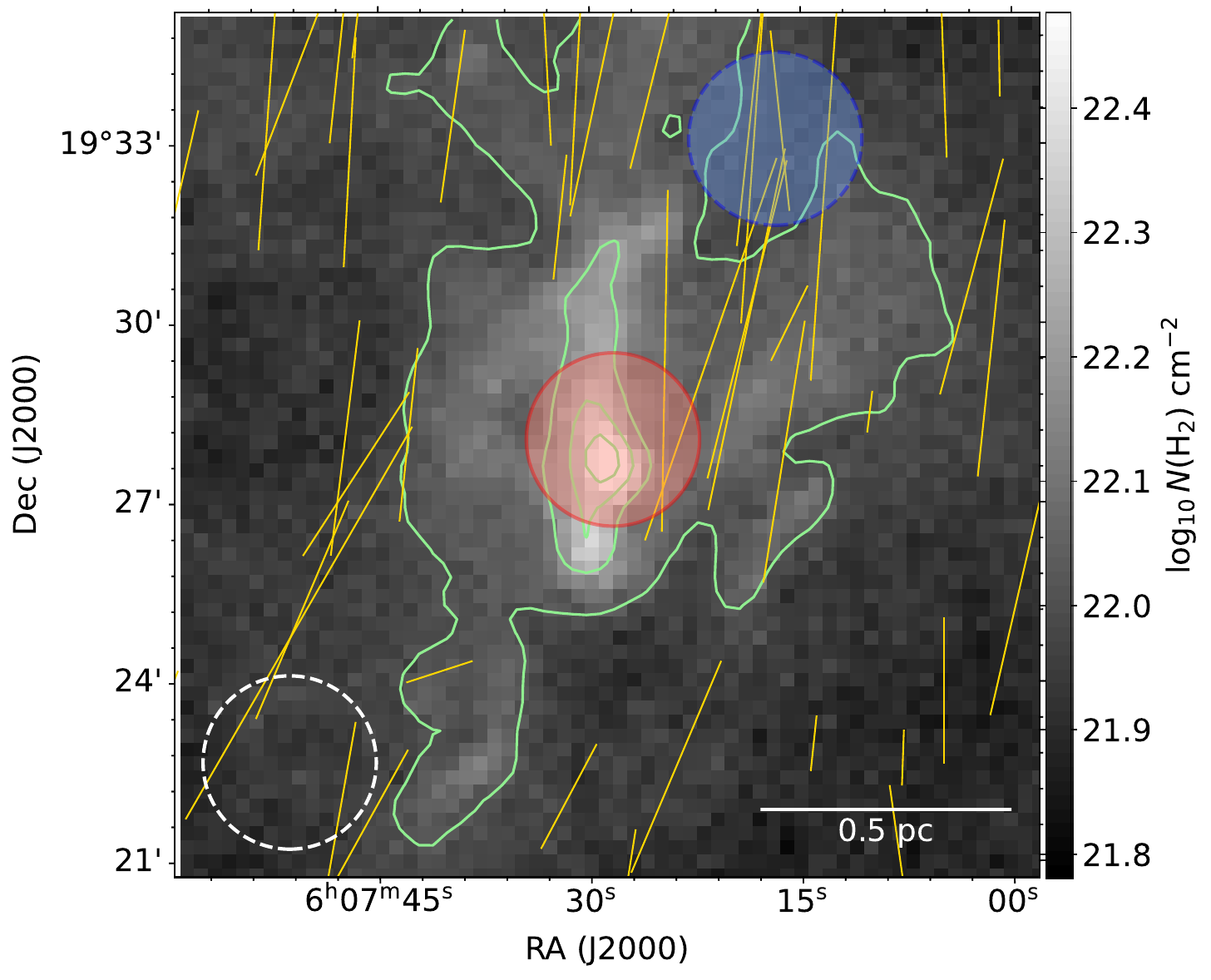}
\caption{Line-of-sight magnetic field detections in B227.
Two circles mark the FAST Zeeman observation positions; red and blue indicate magnetic fields directed away from and toward the observer, respectively. 
The circle size corresponds to the FAST beam size.
The grayscale background shows the ${\rm H_2}$ column density map derived from \textit{Herschel} SPIRE, with green contours at $1.0$, $1.5$, $2.0$, and $2.5\times10^{22}~{\rm cm}^{-2}$.
Yellow segments show optical polarization measurements of background stars \citep{2013Eswaraiah}.
The FAST beam and the 0.5~pc scale bar are shown at the bottom.}
\label{fig:map}
\end{figure}

\section{Results} \label{sec:results}
\subsection{Zeeman Splitting and Magnetic Field Strength} \label{subsec:field_strength}

We obtained two measurements of the line-of-sight magnetic field toward B227 from Zeeman splitting of the HINSA component.
One position is centered on the column density peak of the cloud, where we measure
$B_{\rm los}=+5.9\pm0.6\,\mu{\rm G}$, directed away from the observer, with the molecular
hydrogen column density of
$N({\rm H_2})=(1.70\pm0.05)\times10^{22}\,{\rm cm^{-2}}$.
The second position lies in the northwestern envelope, where we measure
$B_{\rm los}=-5.7\pm0.9\,\mu{\rm G}$, directed toward the observer, with $N({\rm H_2})=(9.70\pm0.06)\times10^{21}\,{\rm cm^{-2}}$
(Figure~\ref{fig:map}).
The opposite signs imply a reversal of the line-of-sight magnetic field over a projected separation of $\sim0.7$~pc ($5.8'$). 
To gain further insight, we compare this line-of-sight reversal with plane-of-sky measurements. 
Optical polarization observations show that the plane-of-sky field is broadly aligned with the elongated cloud, with a slightly wavy morphology \citep{2013Eswaraiah}. Together, these observations may point to a complex three-dimensional magnetic field structure.

\begin{figure}
\centering
\includegraphics[width=\linewidth]{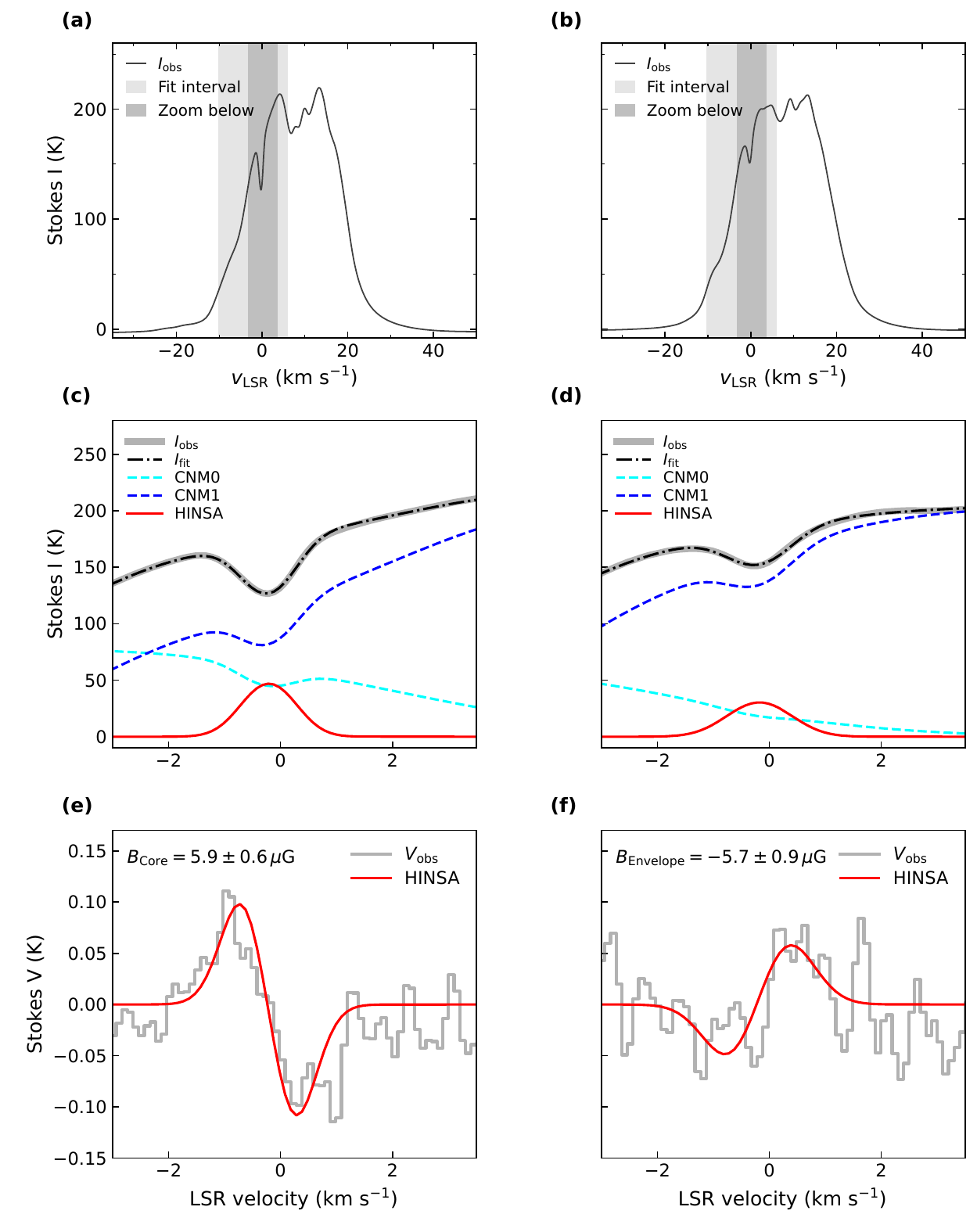}
\caption{Stokes $I(v)$ and $V(v)$ spectra toward the core and envelope positions of B227.
(a) Full observed H\,\textsc{I} spectrum at the core position. 
The light gray band marks the velocity interval used in the spectral fitting, and the dark gray band marks the range enlarged in panels (c)--(f).
(b) Same as panel (a), but for the envelope position.
(c) Stokes $I(v)$ at the core position. 
The red, cyan dashed, and blue dashed curves show the fitted HINSA, CNM0, and CNM1 components along the line of sight. The HINSA absorption is plotted as a positive quantity.
The thick gray curve shows the observed spectrum, and the black curve shows the total fit. 
(d) Same as panel (c), but for the envelope position. 
(e) Stokes $V(v)$ at the core position. 
The gray and red curves show the observed and fitted circular polarization spectra of the HINSA component after subtraction of the CNM contributions. 
(f) Same as panel (e), but for the envelope position.}
\label{fig:spec}
\end{figure}

Figure~\ref{fig:spec} shows the H\,\textsc{I} Stokes $I(v)$ spectra and the HINSA Stokes $V(v)$ profiles.
The full-range H\,\textsc{I} spectra (Figures~\ref{fig:spec}a and \ref{fig:spec}b) show broad, multi-component Galactic H\,\textsc{I} emission, on top of which the HINSA appears as a narrow absorption dip.
We restrict the spectral fitting to the velocity interval of $-10$ to $6$~km~s$^{-1}$ (light gray band) to avoid contamination from the complex Galactic H\,\textsc{I} emission at low Galactic latitudes.
We use a multiple-Gaussian radiative transfer model with Bayesian parameter inference to separate the HINSA absorption from two background cold neutral medium components (Appendix~A).
The HINSA absorption is centered near $-0.2\,{\rm km\,s^{-1}}$, consistent with the systemic velocity of B227 ($v_{\rm sys} \simeq -0.5$~km~s$^{-1}$) \citep{1986Arquilla,2009Stutz,2013Eswaraiah}. 
In Stokes $I(v)$, the red Gaussian components represent the HINSA absorption with fitted FWHM linewidths of approximately $1.11$ and $1.32~{\rm km~s^{-1}}$ at the core and envelope positions.
These values are comparable to the characteristic HINSA linewidths of about $1~{\rm km~s^{-1}}$ \citep{2003LiGoldsmith,2008Krco} and indicate that the absorption arises from the cold interior of the molecular cloud rather than from the surrounding cold or warm neutral medium.
In Stokes $V(v)$, the characteristic S-shaped signatures shown by the red curves indicate Zeeman splitting of the HINSA component.
The rms noise level of the Stokes $V(v)$ spectrum, measured from line-free channels, is $\sigma_V \simeq 10$~mK at both positions.
At the core position (Figure~\ref{fig:spec}e), Stokes $V(v)$ is negative at higher velocities and positive at lower velocities, whereas the envelope position (Figure~\ref{fig:spec}f) shows the opposite pattern.
Forward modelling shows that the observed Zeeman signatures cannot be reproduced by the modelled instrumental polarization (Appendix~C; Figure~\ref{fig:appC}).

\subsection{Gas Kinematics} \label{subsec:gas_kinematics}
We further examined the gas kinematics using the Arecibo GALFA \Hi data together with the FCRAO $^{13}$CO($J=1$--0) and C$^{18}$O($J=1$--0) observations, which trace molecular gas closely associated with the cold atomic component \citep{2005GoldsmithLi}. 

\begin{figure*}
\includegraphics[width=\textwidth]{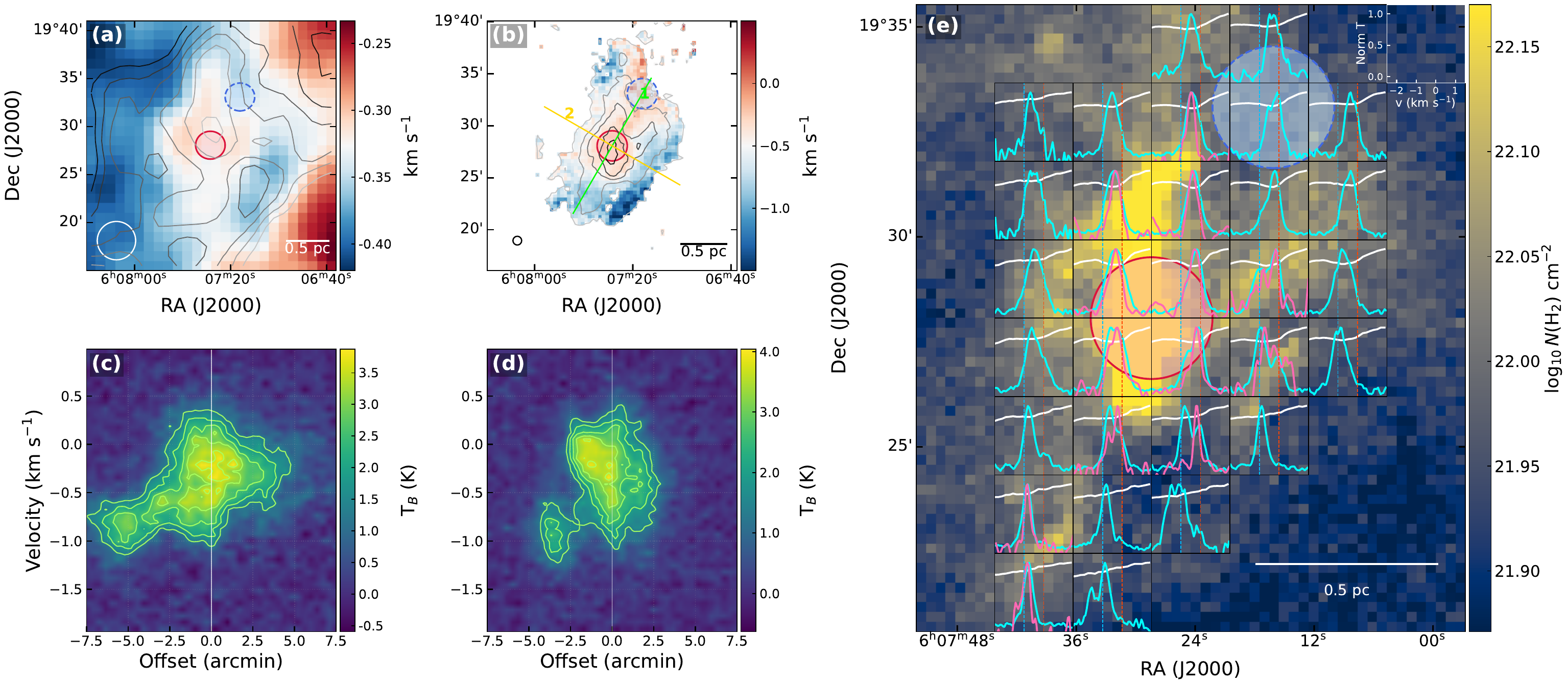}
\caption{Kinematic structure of B227.
(a) \Hi intensity-weighted velocity (moment 1) map derived from the GALFA \Hi data. 
Gray contours show six linearly spaced levels from the 10th to the 90th percentile of the \Hi integrated-intensity (moment 0) distribution within the displayed cutout. Note that the moment 0 contour values increase outward in this region.
The red and blue circles mark the central and envelope Zeeman detection positions, and are shown with the size of the $2.9'$ FAST beam.
The angular resolution of the background data and a \(0.5\) pc scale bar are shown in the lower left and lower right.
(b) $^{13}$CO moment 1 map with $^{13}$CO moment 0 contours at 10\%, 30\%, 50\%, 70\%, and 90\% of its peak value overlaid in gray.
The green and yellow lines indicate two position--velocity (PV) cuts used to construct the PV diagrams in panels (c) and (d).
(c) $^{13}$CO PV diagram extracted along cut~1 shown in panel (b).
(d) Same as panel (c), but for the PV diagram along cut~2.
(e) Grid map of \Hi, $^{13}$CO, and C$^{18}$O spectra overlaid on the H$_2$ column density map derived from \textit{Herschel} data. 
For each grid cell, the white, cyan, and pink spectra show the \Hi, $^{13}$CO, and C$^{18}$O spectra averaged within that cell. All spectra are normalized for display. The blue and red vertical lines in each cell indicate $v=-1$ and $0~{\rm km~s^{-1}}$, respectively.}
\label{fig:co}
\end{figure*}

The large-scale \Hi moment 1 map (Figure~\ref{fig:co}a) shows a velocity field with blueshifted velocities on the eastern side and redshifted velocities on the western side. However, on the smaller scale of the B227 cloud, the velocity variation appears in the opposite sense, indicating a local small-scale velocity difference embedded within the larger-scale gradient.
The $^{13}$CO moment 1 map (Figure~\ref{fig:co}b) also reveals an irregular small-scale velocity field across the cloud, although its detailed morphology differs from that traced by \Hi.
The position--velocity diagrams along two orthogonal cuts (Figures~\ref{fig:co}c and \ref{fig:co}d) show that the emission is continuous in position--velocity space, rather than being produced by two spatially separated clouds. This structure is therefore more likely to reflect velocity differences among clumps or condensations within the same cloud. The grid spectra in Figure~\ref{fig:co}e further show that two velocity components near $0$ and $-1~{\rm km~s^{-1}}$ coexist across B227.
Their relative strengths vary spatially, producing the apparent velocity pattern seen in the moment 1 map.

Interestingly, the reversal of the line-of-sight magnetic field, from $B_{\rm los}=+5.9~\mu{\rm G}$ toward the core to $B_{\rm los}=-5.7~\mu{\rm G}$ toward the envelope, occurs near the transition region between locally blueshifted and redshifted gas in the \Hi velocity fields (Figure~\ref{fig:co}a).
The spatial coincidence suggests a possible connection between the local gas kinematics and the magnetic field structure in B227, which we explore further in Section~\ref{sec:discussion}.

Using the observed $^{13}$CO data, we derive the nonthermal velocity dispersion by subtracting the thermal component from the observed dispersion $\sigma_{\rm obs}$:
\begin{equation}
\sigma_{\rm NT} = \sqrt{\sigma_{\rm obs}^2 - \sigma_{\rm th}^2},
\end{equation}
where the thermal velocity dispersion of the $^{13}$CO molecule is
\begin{equation}
\sigma_{\rm th} = \sqrt{\frac{k_\mathrm{B} T}{m_{^{13}{\rm CO}}}}.
\end{equation}
Here $k_{\rm B}$ is the Boltzmann constant; $m_{^{13}{\rm CO}}$ is the mass of a $^{13}{\rm CO}$ molecule. 
We approximate the gas temperature by the dust temperature derived from spectral energy distribution (SED) fitting, adopting $T=14.00$ and $14.83$~K toward the core and envelope, respectively (Appendix~B). 
Gaussian fits to the corresponding FAST-beam-averaged $^{13}$CO spectra yield velocity dispersions of $\sigma_{\rm obs}=0.58\pm0.11$ and $0.42\pm0.11\,{\rm km\,s^{-1}}$, respectively. 
Using these values, we obtain $\sigma_{\rm NT}=0.58\pm0.12$ and $0.41\pm0.11\,{\rm km\,s^{-1}}$, well above the corresponding thermal dispersions of $0.06$ and $0.07\,{\rm km\,s^{-1}}$. 
The observed linewidths are therefore dominated by nonthermal motions.

\begin{deluxetable*}{lcccccccc}
\tabletypesize{\footnotesize}
\tablewidth{\textwidth}
\setlength{\tabcolsep}{5pt}
\renewcommand{\arraystretch}{1.18}
\tablecaption{Physical Parameters at the Zeeman Detection Positions Assuming $B_{\rm tot}=2|B_{\rm los}|$\label{tab:dynamics}}
\tablehead{
\colhead{Position} & \colhead{$B_{\rm los}$} & \colhead{$B_{\rm tot}$} & \colhead{$N({\rm H_2})^{a}$} & \colhead{$n({\rm H_2})^{b}$} & \colhead{$\sigma_{\rm NT}^{c}$} & \colhead{$V_{\rm A}$} & \colhead{$M_{\rm A}$} & \colhead{$\lambda$} \\
\colhead{} & \colhead{($\mu$G)} & \colhead{($\mu$G)} & \colhead{($10^{21}$ cm$^{-2}$)} & \colhead{($10^3$ cm$^{-3}$)} & \colhead{(km s$^{-1}$)} & \colhead{(km s$^{-1}$)} & \colhead{} & \colhead{}
}
\startdata
Core     & $+5.9 \pm 0.6$ & $11.8 \pm 1.3$ & $17.02 \pm 0.50$ & $7.88 \pm 0.23$ & $0.58 \pm 0.12$ & $0.17 \pm 0.02$ & $5.86 \pm 1.36$ & $11.1 \pm 1.3$ \\
Envelope & $-5.7 \pm 0.9$ & $11.3 \pm 1.8$ & $9.70 \pm 0.06$  & $4.49 \pm 0.03$ & $0.41 \pm 0.11$ & $0.22 \pm 0.04$ & $3.33 \pm 1.06$ & $6.7 \pm 1.2$
\enddata
\tablenotetext{a}{FAST beam-averaged ${\rm H_2}$ column densities derived from \textit{Herschel} data.}
\tablenotetext{b}{Volume densities calculated as $n({\rm H_2})=N({\rm H_2})/L$, assuming a line-of-sight depth of $L=0.7$~pc.}
\tablenotetext{c}{Nonthermal velocity dispersions derived from the FAST beam-averaged $^{13}$CO spectra after subtracting the thermal contribution.}
\end{deluxetable*}

\subsection{Inferred Physical Parameters at the Zeeman Detection Positions}\label{subsec:dynamics}

Table~\ref{tab:dynamics} lists the key physical parameters used to characterize the dynamical state at the two Zeeman detection positions.
The Alfvénic Mach number ($M_{\rm A}$) quantifies the relative importance of turbulent motions to the magnetic field \citep[e.g.,][]{1999Crutcher,1999PadoanNordlund},
\begin{equation}
M_{\rm A} = \frac{\sqrt{3}\,\sigma_{\rm NT}}{V_{\rm A}}.
\end{equation}
The Alfvén speed, originally derived by \citet{1942Natur.150..405A}, is $V_{\rm A}=|B_{\rm tot}|/\sqrt{4\pi\rho}$, where
$\rho=\mu_{\rm H_2}m_{\rm H}n({\rm H_2})$, and $n({\rm H_2})$ is the molecular hydrogen number density.
Here $m_{\rm H}=1.67\times10^{-24}~{\rm g}$ is the hydrogen-atom mass, and
$\mu_{\rm H_2}=2.8$ is the mean molecular weight.
Values of $M_{\rm A} > 1$ indicate that turbulent virial energy dominates over magnetic virial energy.

The dimensionless mass-to-flux ratio, $\lambda$, measures the degree of magnetic criticality and is defined as
\begin{equation}
\lambda \equiv \frac{(M/\Phi)_{\rm obs}}{(M/\Phi)_{\rm crit}},
\end{equation}
with $\lambda<1$ and $\lambda>1$ corresponding to magnetically subcritical and supercritical conditions, respectively. Following the Zeeman convention \citep{Crutcher2012}, we estimate $\lambda$ as
\begin{equation}
\lambda = 7.6\times10^{-21} \frac{N({\rm H_2})}{|B_{\rm tot}|},
\end{equation}
where $N({\rm H_2})$ is the molecular hydrogen column density, taken here as the average within the FAST beam.

The unknown inclination of the magnetic field relative to the plane of the sky introduces uncertainty into the total field strength inferred from Zeeman measurements and, consequently, into derived quantities such as the mass-to-flux ratio $\lambda$ and the Alfvénic Mach number $M_{\rm A}$. 
Adopting $B_{\rm tot}=2|B_{\rm los}|$ as a statistical estimate for randomly
oriented fields \citep{2005HeilesCrutcher} yields total field strengths of $11.8~\mu{\rm G}$ and $11.3~\mu{\rm G}$ toward the core and envelope.
Under this assumption, both Zeeman positions have $\lambda>1$ and are inferred to be magnetically supercritical, suggesting that magnetic support alone may be insufficient to balance gravity (Table~\ref{tab:dynamics}).
For $M_{\rm A}$, we estimate the corresponding molecular hydrogen volume densities as $n({\rm H_2})=N({\rm H_2})/L$, adopting a line-of-sight depth of $L=0.7$~pc. 
This value is taken to be the projected separation between the two observing positions ($5.8'$ at 400 pc), under the assumption that the HINSA-bearing gas extends across both positions. 
The resulting volume densities, the derived Alfvén speeds and Alfvén Mach numbers, therefore depend on this assumed depth.
Under the adopted field strength and depth assumptions, both Zeeman positions have $M_{\rm A}>1$, implying super-Alfvénic conditions in which turbulent motions are dynamically important relative to the magnetic field.
The larger values of both $M_{\rm A}$ and $\lambda$ toward the core than toward the envelope further suggest that the magnetic
field becomes less important from the envelope to the core.

\section{Discussion} \label{sec:discussion}

\subsection{Possible Turbulent Distortion of the Magnetic Field}

The sign reversal in $B_{\rm los}$ suggests that the magnetic field in B227 is not uniformly oriented across the two sampled positions.
Magnetohydrodynamic simulations show that magnetic distortions can arise naturally in self-gravitating or turbulence-dominated clouds, where turbulent motions can drag, twist, and locally reorient the magnetic field, producing complex field morphologies \citep{2012Bertram,2015Chen,2018Chen,2021Barreto-Mota}. 
In B227, as shown in Section~\ref{sec:results}, the change in $B_{\rm los}$ occurs near the boundary between locally blueshifted and redshifted gas in the \Hi velocity fields.
The molecular line emission remains continuous in position--velocity space, favoring internal velocity structure within a single cloud rather than two spatially separated clouds.
The spatial correspondence between the magnetic field sign reversal and the velocity structure suggests that internal shear, converging motions, or interactions among local substructures may be associated with distortions of the magnetic field.

The turbulence in B227 may arise from multiple processes.
Large-scale converging flows could have contributed to the assembly of the cloud, while subsequent gravitational contraction may have enhanced the turbulence and further distorted and locally reoriented the magnetic field as the cloud evolved.
These processes are not mutually exclusive and may operate at different stages of cloud evolution.

\begin{figure}
\centering
\includegraphics[width=\linewidth]{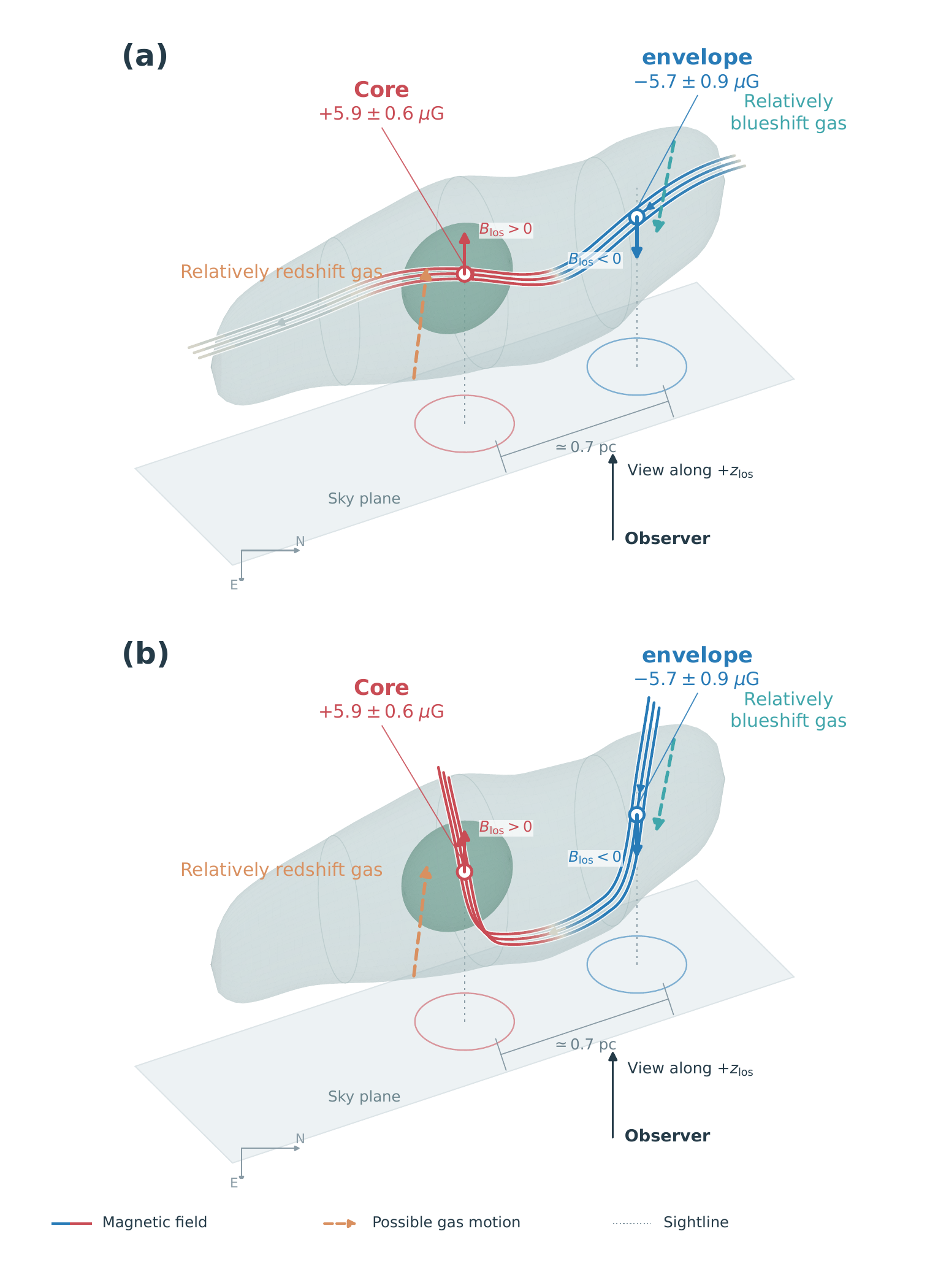}
\caption{Two possible magnetic geometries consistent with the observed line-of-sight sign change. (a) S-shaped continuous bending across the sky plane.
(b) U-shaped fold between the core and envelope. The translucent cloud and green central region represent the molecular envelope and dense core.
Solid arrows along the colored curves indicate the field direction; dashed arrows indicate possible gas motions. Circles and dotted lines mark the sampled positions and sightlines.
Both geometries yield positive (red) and negative (blue) $B_{\rm los}$ toward the core and envelope, corresponding to fields directed away from and toward the observer.}
\label{fig:cartoon}
\end{figure}

Two schematic magnetic field geometries could explain the opposite $B_{\rm los}$ directions observed toward the two positions (Figure~\ref{fig:cartoon}).
Local gas dynamics may bend the field into a U-shaped configuration, whereas a field lying predominantly in the plane of the sky could develop an S-shaped or wavy geometry in which modest line-of-sight bends could produce opposite signs of $B_{\rm los}$. 
The present two Zeeman detections cannot distinguish between these possibilities; future observations are required. 
Spatially resolved Zeeman mapping across B227 could indicate whether the sign reversal is confined to a localized U-shaped bending or whether widespread irregular sign reversals occur throughout the cloud. 
High-resolution dust polarization observations, for example with JCMT/POL-2, could provide the corresponding plane-of-sky field morphology in the dense gas and help determine whether the projected field shows a U- or S-shaped bending near the Zeeman positions.

\subsection{Comparison between Optical Polarization and HINSA Zeeman Observations} \label{subsec:compare}

The apparent tension between our HINSA Zeeman results and the optical polarization study of \citet{2013Eswaraiah} can be understood as a consequence of differences in tracer, column density, volume number density, and the methods used to infer the magnetic field strength.
First, the two studies probe substantially different density regimes. \citet{2013Eswaraiah} adopted a mean extinction of $A_V\simeq1.77$~mag at a position about $3'$ from the cloud center, corresponding to $N({\rm H_2})\simeq1.66\times10^{21}~{\rm cm^{-2}}$ for $N({\rm H_2})/A_V=9.4\times10^{20}~{\rm cm^{-2}~mag^{-1}}$ \citep{1978Bohlin}. This optical polarization measurement is therefore most sensitive to the relatively low-extinction envelope around B227, for which \citet{2013Eswaraiah} adopted $n({\rm H_2})\simeq598~{\rm cm^{-3}}$. In contrast, our Zeeman positions have much larger column densities, $N({\rm H_2})\simeq1.70\times10^{22}~{\rm cm^{-2}}$ toward the center and $9.70\times10^{21}~{\rm cm^{-2}}$ toward the northwestern envelope, higher by factors of $\sim10$ and $\sim6$, respectively. 
These HINSA measurements trace cold \Hi mixed with molecular gas in colder, denser, and well-shielded regions, for which the column densities imply volume number densities of $n({\rm H_2})\simeq7.88\times10^3~{\rm cm^{-3}}$ in the core and $4.49\times10^3~{\rm cm^{-3}}$ in the northwestern envelope assuming a line-of-sight depth of $L=0.7$ pc.

Second, the inferred field strengths depend on different methodologies.
\citet{2013Eswaraiah} derived $B_{\rm pos}\sim80$--$90~\mu{\rm G}$ using the modified DCF and angular-dispersion-function (ADF; \citealt{2009Hildebrand}) methods. 
These methods require a gas velocity dispersion, a polarization angle dispersion, and an adopted gas density. In their analysis, the velocity dispersion was taken from CO emission, while the magnetic field angular dispersion was measured from starlight polarization. Since CO emission and starlight optical polarization may not trace the same gas component or the same depth through the cloud, the derived DCF field strength may contain systematic uncertainties.

To test the sensitivity of the inferred dynamical state in Section~\ref{subsec:dynamics}, we consider the total field strength obtained by combining the line-of-sight and plane-of-sky components, $B_{\rm tot}=(B_{\rm los}^{2}+B_{\rm pos}^{2})^{1/2}$.
For B227, \citet{2013Eswaraiah} reported a DCF-based estimate of $B_{\rm pos}=80$--$90~\mu{\rm G}$. 
Motivated by the systematic offset of a factor of $\sim3$--$5$ between DCF and Zeeman field estimates discussed by \citet{2023Pattle}, we adopt $B_{\rm pos}=85/4~\mu{\rm G}$ as an illustrative rescaling. 
This gives $B_{\rm tot}\simeq22~\mu{\rm G}$ at both positions.
Using $n({\rm H}_2)=1100\,{\rm cm}^{-3}$ from \citet{2005GoldsmithLi} and an assumed line-of-sight depth of $0.7$ pc gives a column density of $2.38\times10^{21}\,{\rm cm}^{-2}$. Together with $\sigma_{\rm NT}=0.74\,{\rm km\,s}^{-1}$ from \citet{2013Eswaraiah}, these inputs yield results of $\lambda\simeq0.82$ and $\mathcal{M}_{A}\simeq1.48$ at both positions.
These values should be regarded as illustrative rather than as an independent determination of the magnetic criticality of B227. The DCF-Zeeman rescaling is not calibrated specifically for this cloud, and the adopted gas parameters and line-of-sight depth introduce additional uncertainties. 
Although the illustrative value of $\lambda$ is close to unity, these uncertainties preclude a firm classification of the magnetic criticality at either Zeeman position.

\subsection{Limitations of Interpreting Mass-to-flux Ratios from Zeeman Measurements}

The opposite $B_{\rm los}$ directions between the center and envelope of B227 pose a critical challenge to the assumption of uniform, parallel magnetic fields that has been widely adopted for mass-to-flux ratio calculations in previous Zeeman works.
For instance, a Zeeman observation with a large beam covering both the center and envelope positions of B227 would yield a substantially
reduced net $B_{\rm los}$, producing a $\lambda$ much larger than the values listed in Table~\ref{tab:dynamics}.
A separate limitation arises from geometric projection.
Even for a spatially uniform field, $|B_{\rm los}|$ can be much smaller than the total field strength if the field lies close to the plane of the sky.
In this case, adopting the statistical conversion $B_{\rm tot}=2|B_{\rm los}|$ can underestimate the total field strength and consequently overestimate $\lambda$.

Our B227 results may therefore reveal the inherently complex structure of magnetic fields in a starless cloud where magnetic fields are less important.
While the mass-to-flux ratio remains a powerful diagnostic for evaluating the relative importance of gravity and magnetic support for a cloud with nearly uniform magnetic fields, its utility diminishes significantly in the presence of complex field structures. 
Without adequate angular resolution and constraints on the three-dimensional magnetic field geometry, mass-to-flux ratios inferred from spatially averaged Zeeman observations must be interpreted with caution.

\section{Conclusions}
\label{sec:conclusions}

We have presented FAST HINSA Zeeman observations toward the starless cloud B227, together with GALFA-\Hi, FCRAO CO, and \textit{Herschel} dust data. Our main findings are as follows.

\begin{enumerate}
\item We detect opposite line-of-sight magnetic fields in the HINSA component on sub-pc scales within the starless cloud B227 through Zeeman splitting. 
This sign reversal shows that the line-of-sight magnetic field component in B227 cannot be described by a single uniform orientation across the two sampled positions.

\item 
The $B_{\rm los}$ reversal occurs near changes in the line-of-sight velocity field, suggesting a possible association between the magnetic field structure and local gas kinematics. The inferred super-Alfvénic conditions are consistent with an important role for turbulent motions, which may have contributed to the observed magnetic field structure.

\item The mass-to-flux ratios inferred from Zeeman measurements should be interpreted with caution, 
because oppositely directed line-of-sight fields can partially cancel each other when averaged along the line of sight or within the telescope beam, making a single $B_{\rm los}$ measurement unrepresentative of the magnetic flux threading the cloud.

\end{enumerate}

\begin{acknowledgments}
This work was supported by the National Natural Science Foundation of China (12588202). 
The Five-hundred-meter Aperture Spherical radio Telescope (FAST) is operated by the National Astronomical Observatories, Chinese Academy of Sciences.
We are grateful to Prof.\ C.\ Eswaraiah for kindly sharing the optical polarization data used in this work.

T.-C.~C.\ was supported by the National Natural Science Foundation of China (NSFC) under Grant No.~12588202 as a visiting scholar from November 2025 to March 2026.
T.-C.~C.\ gratefully acknowledges the hospitality and academic environment provided by the Department of Astronomy at Tsinghua University during his time as a self-supported Visiting Scholar from October 2025 to June 2026.
T.-C.~C.\ gratefully acknowledges the Shanghai Astronomical Observatory at the Chinese Academy of Sciences and the Kavli Institute for Astronomy and Astrophysics at Peking University for providing support during his visits in April and May 2026.

The authors used ChatGPT (OpenAI) to assist with English language editing and the refinement of the manuscript text. All AI assisted output was critically reviewed and revised by the authors, who take full responsibility for the final content.

\end{acknowledgments}

\begin{contribution}

C.L. led the data analysis and wrote the manuscript. D.L. and T.-C.C. conceived the project and supervised the work. D.L. secured funding and revised the manuscript. T.-C.C. contributed to the data reduction, interpretation and writing. C.H. and T.R. contributed to the interpretation through project discussions, and T.R. also revised the manuscript. S.J. provided the dust-derived column densities and contributed to the writing. X.C. provided the measured FAST far-field beam patterns. E.S. and Y.N. contributed to discussions and interpretation. All authors reviewed and approved the manuscript.

\end{contribution}

\appendix
\twocolumngrid

\makeatletter
\@addtoreset{figure}{section}
\makeatother
\renewcommand{\thefigure}{\Alph{section}\arabic{figure}}

\section{Multiple-Gaussian Model and Bayesian Inference}

\subsection{Radiative Transfer Model for Stokes \texorpdfstring{$I(v)$}{I(v)}}

To model the HINSA component embedded in the complex Galactic \Hi spectrum and isolate its intrinsically weak Zeeman splitting signal, we adopt the multiple-Gaussian radiative transfer framework of \citet{Heiles2003} and \citet{2022Ching}. In this model, the observed \Hi spectrum along the line of sight is represented as the superposition of cold neutral medium (CNM), warm neutral medium (WNM), and HINSA absorption components.

For the CNM components, the brightness temperature is written as
\begin{equation}
I_{\rm CNM}(v) =
\sum_{n=1}^{N}
I_{{\rm CNM},n}
\left(1 - e^{-\tau_n(v)}\right)
e^{-\sum_{m=0}^{n-1} \tau_m(v)},
\end{equation}
where the optical depth profile of each component is
\begin{equation}
\tau_i(v)=\tau_i \exp\left[-\frac{1}{2} \left(\frac{v-v_{0,i}}{\sigma_{v,i}}\right)^2\right].
\end{equation}

The HINSA component is treated as a purely absorbing layer embedded in the foreground CNM. 
It therefore contributes only to the optical depth term and does not produce intrinsic emission.

The WNM is modeled as a Gaussian emission component and treated as a pure emission source because of its small optical depth \citep{Heiles2003}.
\begin{equation}
I_{\rm WNM}(v) =
\sum_{k=1}^{K}
I_{{\rm WNM},k}
e^{-\frac{1}{2}\left(\frac{v-v_{0,{\rm WNM}}}{\sigma_{v,{\rm WNM}}}\right)^2}
e^{-\sum_{m=0}^{k-1}\tau_m(v)} .
\end{equation}

The total Stokes $I$ spectrum is then
\begin{equation}
I(v)=I_{\rm CNM}(v)+I_{\rm WNM}(v).
\end{equation}

In practice, we restrict the spectral fitting to the velocity interval containing the HINSA feature of interest. Limiting the fit to this range avoids modeling the full complexity of the Galactic \Hi emission profile and keeps the number of free parameters manageable. Initial parameter guesses are obtained from Savitzky--Golay filtering and preliminary least-squares decomposition. Within this interval, the spectrum is modeled with one HINSA component and two CNM components along the line of sight, with no WNM component included.

\subsection{Zeeman Modeling of Stokes \texorpdfstring{$V(\nu)$}{V(nu)}}

We model the Zeeman effect in the \Hi absorption line by computing the
frequency-shifted right- and left-circularly polarized (RCP and LCP) spectral
components separately. In the presence of a line-of-sight magnetic field
$B_{\rm los}$, the two circularly polarized components are shifted symmetrically
about the rest frequency $\nu_0$ by
\begin{equation}
    \nu_z = \frac{Z}{2}\,B_{\rm los},
\end{equation}
where $Z = 2.8~{\rm Hz}\,\mu{\rm G}^{-1}$ is the Zeeman splitting coefficient
of the \Hi 21~cm line. 
The correspondence between the
$\pm\nu_z$ shifts and the RCP/LCP senses depends on both the sign of $B_{\rm los}$
and whether the line appears in emission or absorption.
Since the HINSA feature is observed in absorption, we follow the convention of \citet{Robishaw2008} in which a positive $B_{\rm los}$ corresponds to a field directed away from the observer.

RCP and LCP propagate independently, their brightness temperature spectra
are computed with the same radiative transfer formalism as Stokes $I$, but with
the optical depth profiles shifted to central frequencies $\nu_0 \pm \nu_z$ and
each carrying half the total line intensity, $T_{\rm RCP} = T_{\rm LCP} =
I_{\rm peak}/2$. Following the IAU definition, the Stokes $V$ spectrum is then
\begin{equation}
    V(\nu) = T_{\rm RCP}(\nu) - T_{\rm LCP}(\nu) + c\,I(\nu),
\end{equation}
where the last term accounts for instrumental leakage from Stokes $I$ into Stokes $V$, with leakage coefficients $c = 0.139\%$ measured at the core position and $c = 0.055\%$ measured at the envelope position.

The $2.9'$ FAST beam corresponds to approximately $0.34$ pc at 400 pc. The inferred $B_{\rm los}$ therefore represents an effective, HINSA-weighted average over the volume sampled within the beam and along the line of sight; unresolved field reversals may partially cancel and reduce its measured magnitude.

\subsection{Bayesian Framework}

We fit the spectral models to the observed Stokes $I$ and $V$ profiles using
Bayesian inference. Bayes' theorem gives the posterior probability distribution
of the model parameters $\theta$ as
\begin{equation}
    p(\theta \mid d, m) = \frac{p(\theta \mid m)\, p(d \mid \theta, m)}{p(d \mid m)},
\end{equation}
where $d$ denotes the observed spectrum and $m$ the adopted radiative transfer
model. The model parameters $\theta$ comprise the peak brightness temperature $I_{\rm peak}$, central optical depth $\tau$, centroid velocity
$v_0$, and velocity dispersion $\sigma_v$ of each spectral component; the
HINSA component has no free $I_{\rm peak}$ parameter, as it contributes only absorption.

We adopt uniform priors over broad parameter ranges,
\begin{equation}
    p(\theta \mid m) = \mathrm{const.},
\end{equation}
which encode minimal prior information and ensure that the posterior is driven by the data.

Assuming independent Gaussian noise, the likelihood for a single channel $k$ is \citep{Kester2021}
\begin{equation}
    \mathcal{L}(x_k) = \sqrt{\frac{1}{2\pi{\sigma_k}^2}}
    \exp\left(-\frac{1}{2}\, \left(\frac{y_k - d_k}{\sigma_k}\right)^2\right),
\end{equation}
where $d_k$ is the observed value, $y_k$ is the model prediction, and $\sigma_k$ is the adopted noise estimate for channel $k$. 
For the high S/N Stokes $I$ spectra, we adopt a constant rms estimated from line-free channels.
For the much weaker Stokes $V$ signal, we use local noise estimates to account for channel-dependent fluctuations: $\sigma_k$ is the mean of the standard deviations in the ten channels on either side.

Assuming the channels are independent,
the total log-likelihood is
\begin{equation}
    \ln \mathcal{L} = \sum_k \left\{
    -\frac{1}{2}\left(\frac{y_k - d_k}{\sigma_k}\right)^2
    - \frac{1}{2}\ln(2\pi) - \ln{\sigma_k}
    \right\}.
\end{equation}

The inference proceeds in two sequential steps. We first fit the Stokes $I$ spectrum and sample the posterior distributions of all radiative-transfer parameters ($I_{\rm peak}$, $\tau$, $v_0$, and $\sigma_v$ for each spectral component) using the Markov chain Monte Carlo (MCMC) sampler \texttt{emcee} \citep{ForemanMackey2013}. In the second step, the Stokes $V$ spectrum is fitted with the Stokes $I$ parameters fixed at their posterior mean values; the only free parameters are the Zeeman frequency shifts $\nu_z$ of the individual components and the leakage coefficient $c$. This two-step strategy exploits the higher signal-to-noise ratio of Stokes $I$ to constrain the line profile, and isolates the weak Zeeman signature in Stokes $V$ without the degeneracies that would arise in a simultaneous fit. Parameter estimates and uncertainties are derived from the marginalized posterior distributions.
As the two CNM Zeeman signatures are weaker and more uncertain than that of the HINSA component, we report only the HINSA Zeeman splitting in the results.

\subsection{Robustness of Gaussian decomposition}
\label{app:decomposition_robustness}

\begin{figure}
\centering
\includegraphics[width=\linewidth]{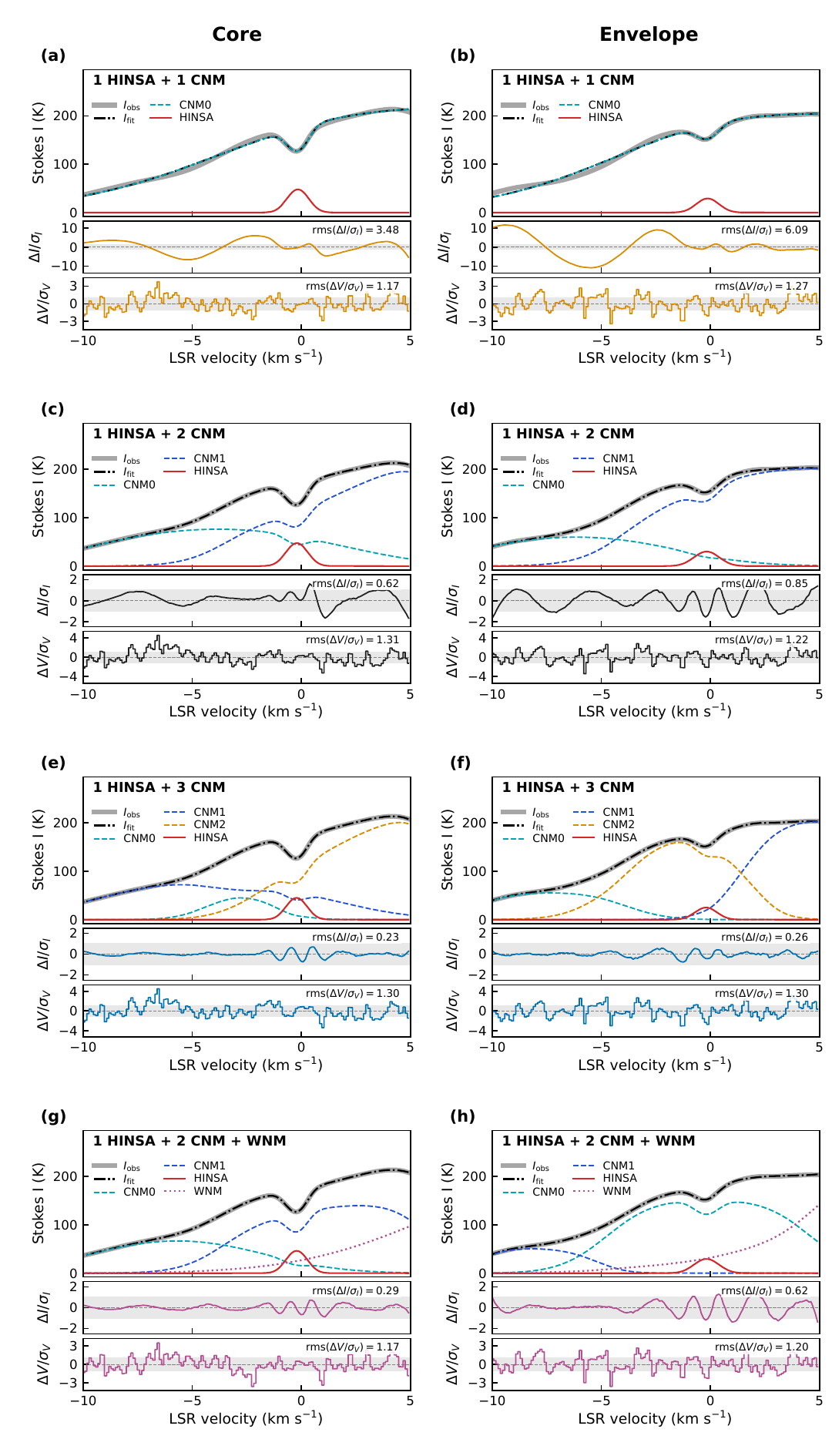}
\caption{Comparison of Gaussian decompositions and residuals for different numbers of components toward the core (left) and envelope (right).
Within each panel, the upper plot shows the observed Stokes~$I$ spectrum (grey), the total model (black dash-dotted), and the
individual emission/absorption contributions (coloured dashed or dotted curves). The red curve shows the HINSA absorption, plotted as a positive quantity.
The two lower plots show the normalized residuals, $\Delta I/\sigma_I$ and $\Delta V/\sigma_V$.
Grey shading spans normalized residuals between $-1$ and $+1$,
corresponding to $\pm1$ times the noise scale.
The rms of the normalized residuals is indicated in each plot.
}
\label{fig:decomposition_residuals}
\end{figure}

\begin{figure}
\centering
\includegraphics[width=\linewidth]{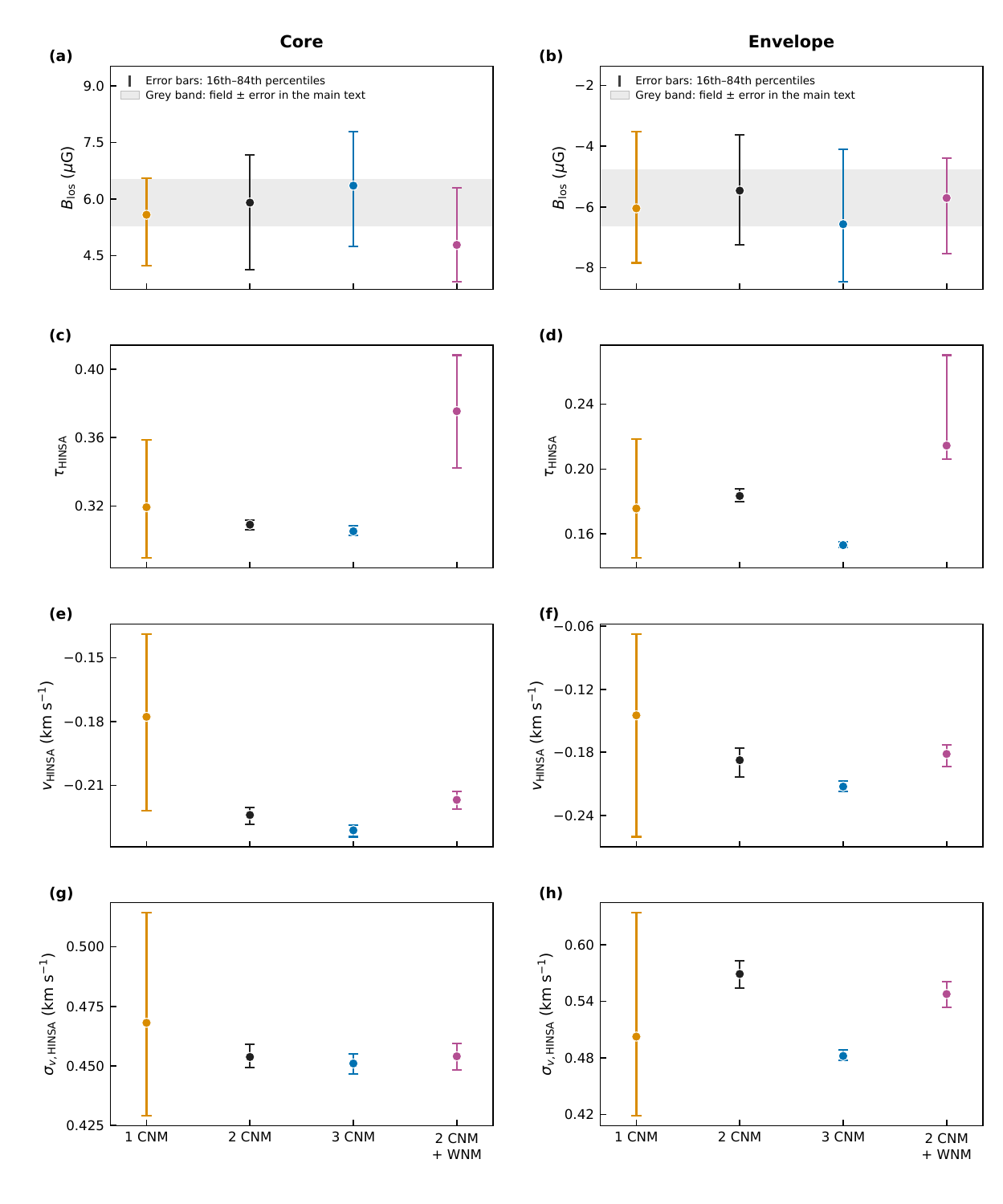}
\caption{Sensitivity of the inferred magnetic field and HINSA parameters to the Gaussian decomposition in the core (left) and envelope (right). 
From top to bottom, the panels show $B_{\rm los}$, the peak HINSA optical depth, central velocity, and velocity dispersion.
Points denote the least-squares best fits for all four models. 
Error bars show the 16th--84th percentile intervals from 256 bootstrap refits.
Grey bands in the top panels show magnetic field uncertainties repotted in the main text.
}
\label{fig:decomposition_parameters}
\end{figure}

To assess the robustness of the Gaussian decomposition, we tested several sets with different component numbers: one HINSA component with one, two (adopted in this work), or three CNM components, and a two-CNM model with an additional broad WNM component.
Alternative models were fitted using multiple-start least squares with the same radiative transfer, Zeeman prescriptions and spectral weights.

Figure~\ref{fig:decomposition_residuals} compares the decompositions and normalized residuals.
The Stokes~$I$ noise scales, estimated from line-free channels, are 1.04 and 0.78~K for the core and envelope, respectively. Stokes~$V$ residuals are normalized by the channel-dependent noise rms used in the original analysis.
The one CNM model leaves pronounced systematic residuals, with $I$ residual rms values of 3.63 and 4.74~K, larger than the noise rms.
These decrease to 0.65 and 0.66~K for the two-CNM reference, corresponding to 0.62 and 0.85 times the noise rms.
The two-CNM model therefore reproduces both spectra to within the noise level.
Adding a third CNM component further reduces these residuals, but pushing them well below the noise level may introduce overfitting. 
Therefore, to reduce parameter degeneracy while still keeping the residuals consistent with the noise level, we adopted the simpler two-CNM model.

Including a broad WNM component also reduces the Stokes~$I$ residual, but does not produce substantial improvement. Moreover, the Gaussian parameters of the WNM component itself depend strongly on the fitting boundaries: the more relaxed the bounds are, the closer the WNM amplitude approaches zero. Therefore, we also omitted the WNM component in our current fit over a limited velocity range.

For a consistent parameter comparison, all four configurations were also evaluated using least-squares best fits.
Figure~\ref{fig:decomposition_parameters} shows how the resulting $B_{\rm los}$ and fitted HINSA parameters vary among the tested decompositions, together with their 16th--84th percentile intervals. 
Across all configurations, $B_{\rm los}$ ranges from $+4.8$ to $+6.4~\mu{\rm G}$ at the core position and from $-6.6$ to $-5.7~\mu{\rm G}$ at the envelope position. 
These values are largely consistent with the results in the main text within the uncertainties.
The sign reversal is therefore robust against the choice of decomposition.

Finally, we checked the sensitivity to initialization using 72 least-squares runs per model at each position, including randomized starting values and perturbations around previously obtained solutions.
For the two-CNM model, 66 runs at each position recovered the best-fitting minimum, and subsequent Zeeman fits yielded consistent HINSA field strengths at the quoted precision.
This demonstrates the reproducibility of the best-fitting solution under the tested initializations.

\section{Gas Column Density from SED Fitting}\label{appendix:sed}

\setcounter{equation}{0}

We derive the gas column density by fitting the SEDs with a modified graybody model \citep{Hildebrand1983QJRAS..24..267H}, following the approach described in \citet{Jiao2025}. The flux density $S_{\nu}$ at
frequency $\nu$ observed over solid angle $\Omega$ is
\begin{equation}
  S_{\nu} = \Omega B_{\nu}(T_{d})(1-e^{-\tau_{\nu}}),
\label{eq1}
\end{equation}
where $\tau_{\nu}$ is the optical depth at frequency $\nu$ and
\begin{equation}
  B_{\nu}(T_{d}) = \frac{2h\nu^3}{c^2}
    \left(e^{h\nu/(k_{\rm B}T_{d})}-1\right)^{-1},
\label{eq2}
\end{equation}
is the Planck function for dust temperature $T_{d}$. The column density $N$ is then
\begin{equation}
N=\frac{g\tau_{\nu}}{\kappa_{\nu}\mu m_{\rm H}},
\end{equation}
where $g = 100$ is the gas-to-dust mass ratio, $\kappa_{\nu}=\kappa_\mathrm{1000\,GHz}(\nu/1000\mathrm{~GHz})^{\beta}$ is the dust opacity, $\mu = 2.8$ is the mean molecular weight, and $m_{\rm H}$ is the mass of a hydrogen atom. Following \citet{Roy2014}, we adopt a dust opacity per unit mass at 1000~GHz of $\kappa_\mathrm{1000\,GHz} = 0.1\mathrm{~cm^{2}~g^{-1}}$ \citep{Ossenkopf1994}.
The emissivity index was fixed at $\beta=1.8$ at both positions. The derived dust temperatures are $T_{\rm d}=14.00$~K toward the core and $14.83$~K toward the envelope, evaluated over the corresponding FAST beams.

The quoted uncertainties in the SED-derived column densities are formal fitting uncertainties under the adopted dust model. They do not include the full systematic uncertainties associated with the dust opacity, flux calibration, or the assumption of a fixed emissivity index, $\beta=1.8$.

\section{Verification of Instrumental Polarization Effects}

\subsection{Beam Squint and Pseudo-Stokes $V$}
Measurements of Zeeman splitting from circular polarization spectra can in principle be contaminated by instrumental polarization. 
In single-dish observations, the most relevant effect is beam squint, in which the effective pointing centers for opposite circular polarizations (RCP and LCP) are slightly displaced on the sky \citep{RobishawHeiles2021, Heiles2022RHSTK}. 
Because Stokes $V$ is calculated from the difference between these two circular polarizations, spatial gradients in the Stokes $I$ brightness distribution can enhance the beam-squint effect. In particular, when the emission velocity gradient is aligned with the beam-squint axis, the resulting profile can become derivative-like and mimic the S-shaped signature of Zeeman splitting \citep{ Heiles2022RHSTK,2025Ching}.
In that case, purely instrumental polarization can generate a pseudo-Stokes $V$ spectrum even in the absence of any astrophysical magnetic field.
We therefore evaluated the maximum instrumental contribution expected for our FAST polarization observations and compared it directly with the observed Stokes $V$ spectra.

\subsection{Forward Modeling of the Instrumental Spectrum}

To estimate the instrumental contribution, we constructed a forward model for the instrumental Stokes spectra produced solely by the convolution of the beam patterns with the surrounding \Hi emission. The model requires two ingredients: (1) the measured far-field FAST beam patterns, especially the Stokes $V$ beam that characterizes the beam-squint response, and (2) a 3D Stokes $I$ cube describing the \Hi brightness distribution in the vicinity of the target.

We adopted the measured FAST 19-beam far-field patterns in Stokes $I$ and $V$ \citep{Chen2025,2025Ching}. As the sky brightness input, we used a GALFA \Hi cube centered on B227. Because the GALFA data are already convolved with the Arecibo beam, we first deconvolved the cube to estimate the intrinsic sky brightness distribution prior to observation by FAST.

For each velocity channel, the deconvolved \Hi brightness image was convolved with the measured FAST Stokes $I$ and Stokes $V$ beam patterns.
Repeating this procedure over all velocity channels yields the expected instrumental spectra $I_{\rm inst}(v)$ and $V_{\rm inst}(v)$ produced purely by instrumental beam effects. The resulting $V_{\rm inst}(v)$ therefore represents the pseudo-Stokes $V$ spectrum expected in the absence of any intrinsic Zeeman splitting.

\subsection{Comparison with the Observed Zeeman Signal}

\begin{figure}
\centering
\includegraphics[width=\linewidth]{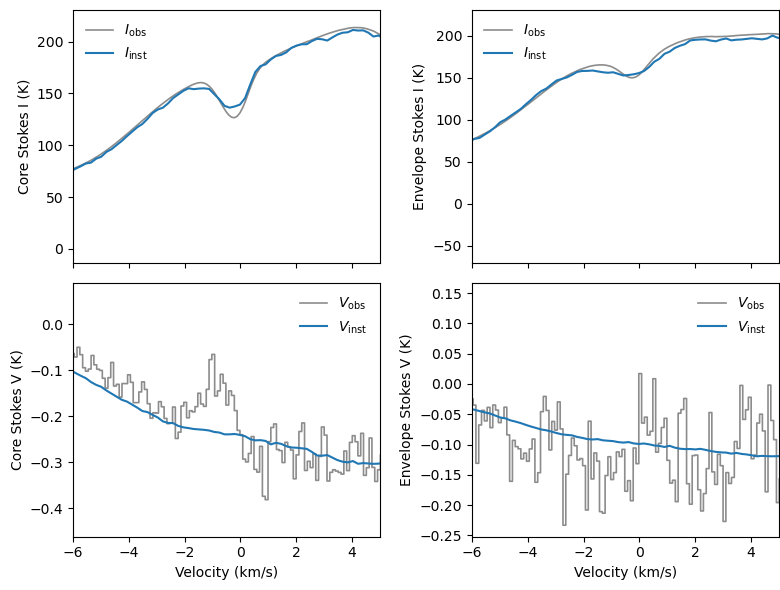}
\caption{Modeled instrumental polarization spectra compared with the observations at the B227 core and envelope positions.
The upper and lower panels compare observed Stokes $I$ and $V$ spectra ($I_{\rm obs}, V_{\rm obs}$) with modeled instrumental spectra ($I_{\rm inst}, V_{\rm inst}$) predicted from the measured FAST far-field beam patterns \citep{Chen2025}.
}
\label{fig:appC}
\end{figure}

We compared the forward-modeled instrumental spectra $I_{\rm inst}(v)$ and $V_{\rm inst}(v)$ with the observed spectra at the core and envelope positions. The modeled Stokes $I$ spectra are largely consistent with the observations, supporting the reliability of this procedure. 
In contrast, the modeled Stokes $V$ spectra vary monotonically across the HINSA velocity interval and do not reproduce the characteristic S-shaped profile expected from Zeeman splitting (Figure~\ref{fig:appC}). Furthermore, the Zeeman signatures detected toward the core and envelope positions have opposite signs while occurring at nearly identical velocities (Section~\ref{subsec:field_strength}). Such a reversal would require a highly fine-tuned beam--velocity coupling if it were caused by instrumental polarization, which is not supported by our simulations.

These results demonstrate that the observed Stokes $V$ spectra cannot be explained by instrumental polarization effects. We therefore conclude that the detected circular polarization signals arise from genuine Zeeman splitting of the HINSA component and reflect the line-of-sight magnetic field within the B227 molecular cloud.

\bibliographystyle{aasjournalv7}
\bibliography{references}{}

\end{document}